\documentclass[sigconf]{acmart}

\usepackage{booktabs}
\usepackage{tikz}
\usetikzlibrary{arrows.meta,positioning,fit,backgrounds}

\setcopyright{none}
\acmConference[Conference '27]{Conference name}{2027}{City, Country}
\renewcommand\footnotetextcopyrightpermission[1]{}
\begin{document}

\title{A Model for Cryptography Artifacts}

\author{Ashish Kundu, Ramana Kompella}
\affiliation{%
  \institution{Cisco Research}
  \country{San Jose, USA}}

\begin{abstract}
Cryptography artifacts are unlike other artifacts: they rest on mathematical hardness, carry security properties, and determine the security of the contexts in which they are used.  Managing, inventorying, updating, composing, onboarding and offboarding them at the required security levels, as post-quantum migration, cryptographic agility and AI-based cryptanalysis demand, calls for a better model for their representation, storage and management. We present such a model. Twelve facets describe an artifact, from goals and hardness assumptions to provider, deployer and consumer configurations and the preconditions and postconditions of each operational state; nine further aspects record its origin, assurance and fitness (composable, agile, hybrid, quantum-safe, resistant to AI-based cryptanalysis). Eight graphs, with consistency checks, capture goals, assumptions, hardness, composition, interaction and deployment. Entropy sources, including verifiable entropy and randomness, are dependent artifacts. Each artifact is a package of files with queryable metadata, represented in cryptographic bills of materials. A lifecycle with operational and security states propagates security states along dependencies. Requirements for operation, auditability and observability include that no observation facility, at any privilege level, may reveal secrets or information that could lead to a side channel. Implementation best practices from NIST standards and cryptographic engineering are organized by facet and phase. The work is conceptual; a hybrid TLS ciphersuite is the running example.
\end{abstract}

\ccsdesc[500]{Security and privacy~Cryptography}
\keywords{cryptography artifacts, ciphersuites, dependency graphs, entropy, verifiable randomness, lifecycle, auditability, observability, attack graphs, packaging}

\maketitle

\section{Introduction}

\paragraph{Topic.}
This paper is about understanding cryptography as a collection of \emph{artifacts}: cryptographic primitives, algorithms, protocols, ciphersuites, implementations and their configurations at each level, together with the other artifacts on which they depend, such as entropy sources, hardware, firmware, software and policies. We offer a model of these artifacts: what they are, what describes each of them, how their structure is represented, and how they behave over their lifetime.

\paragraph{Problem.}
A cryptographic primitive is normally specified, analyzed and standardized in isolation. What an organization deploys is different: an implementation of a ciphersuite, configured by a supplier, a deployer and a consumer, running on hardware and firmware, drawing on an entropy source, and subject to compliance and export policies. Consider a TLS server. Its security depends on the key exchange and encryption algorithms it negotiates, on the library that implements them, on the configuration that decides which of them are enabled, on the random bits that generate its keys, on the platform and firmware under it, and on the policies that constrain which algorithms may be used. The security of the whole depends on every one of these artifacts and on the relationships among them, yet there is no common way to describe the artifacts, their dependencies, their lifecycle and their operational requirements.

\paragraph{Why a new model.}
Cryptography artifacts are unlike other artifacts, for three reasons. First, their \emph{mathematical properties and roots}: they rest on hard problems from mathematics and complexity theory, so the strength of an artifact is tied to assumptions that no inspection of code or configuration can settle. Second, their \emph{security properties}: they are built to achieve stated goals, such as confidentiality, integrity, authenticity and forward security, under stated threat, trust and entropy assumptions. Third, the \emph{implications for the security of the contexts in which they are used}: every system, protocol and device that relies on a cryptography artifact inherits its strength and its weaknesses, as the cases of Section~\ref{sec:example} show. Managing, inventorying, updating, composing, onboarding and offboarding such artifacts while maintaining the required levels of security therefore needs a better model for their representation, storage and management; the models used for other artifacts do not capture these properties.

\paragraph{Motivation.}
Four developments make such a common description necessary. First, \emph{better cryptographic engineering}: practices for validated modules, entropy, key management and configuration exist (Section~\ref{sec:impl}), but they apply to different artifacts at different times, and engineers need to see which practice applies where. Second, \emph{migration to post-quantum cryptography}: NIST has standardized post-quantum key establishment and signature algorithms~\cite{fips203,fips204,fips205} and has published a plan for transitioning to them~\cite{ir8547}. Migrating means finding every artifact that uses an algorithm that will be replaced, and every artifact that depends on it. Third, \emph{cryptographic agility}: being able to change algorithms, ciphersuites and configurations without rebuilding everything requires knowing what is composed of what, and what depends on what. Fourth, \emph{AI-based cryptanalysis}: machine learning has already been used to improve attacks on reduced-round block ciphers~\cite{gohr19}, so the hardness assumptions on which artifacts rest need to be explicit and revisable, and AI models themselves appear among the elements that artifacts depend on. In all four, a structure of artifacts, and a clear understanding of their requirements and explanations, is required.

\paragraph{Why study it.}
\emph{Theoretically}, the hardness problems and assumptions that a primitive rests on become explicit, and their relation to goals, subgoals and configurations can be traced. \emph{Conceptually}, one vocabulary covers algorithms, protocols, ciphersuites, hybrid and distributed constructions, and everything they depend on. \emph{Practically}, failures often arise outside the algorithm: a weakened entropy source, a misconfiguration, an unpatched dependency (Section~\ref{sec:example}). Making dependencies and lifecycle states explicit supports analysis, audit and migration.

\paragraph{Closest prior work.}
Provable security reasons about goals and hardness assumptions for a protocol or primitive~\cite{bellare93,canetti01}. Standards govern entropy sources, key management and module validation~\cite{sp80090b,sp80057,fips1403}. Attack trees organize threats as a graph~\cite{schneier99}. Bills of materials, including cryptographic ones, inventory components~\cite{cyclonedx,ntiasbom}. Attack graphs describe multi-step attack paths, including paths through cryptographic components~\cite{graphene24,crystalball24}. Each addresses one facet; Section~\ref{sec:related} gives the detail.

\paragraph{Approach.}
We define the artifact types and the artifacts they depend on, so that they can be represented, stored and managed. We describe each artifact by twelve facets, represent its structure with a family of graphs, and place it in a lifecycle with operational and security states, operational requirements, and auditability and observability requirements. We then organize implementation best practices by the same facets and phases. A hybrid TLS ciphersuite serves as a running example.

\paragraph{Contributions.}
\begin{enumerate}
  \item A model of cryptography artifacts and of the artifacts they depend on, including entropy sources and verifiable randomness (Section~\ref{sec:artifacts}).
  \item A twelve-facet description of an artifact, from goals to preconditions and postconditions, and nine further aspects covering origin, assurance and fitness (Section~\ref{sec:facets}).
  \item Eight graph representations for goals, threat and trust assumptions, hardness assumptions, composition, interaction and deployment, with consistency checks across them (Section~\ref{sec:graphs}).
  \item A lifecycle with operational states, security states, propagation of security states along dependencies, and the lifecycle of secrets (Section~\ref{sec:lifecycle}).
  \item Operational, auditability and observability requirements, including the principle that secrets are never observable (Section~\ref{sec:ops}).
  \item A packaging of each artifact as a set of files with queryable metadata (Section~\ref{sec:package}).
  \item Implementation best practices from NIST standards and cryptographic engineering, organized by facet and lifecycle phase (Section~\ref{sec:impl}).
  \item A representation of artifacts in a cryptographic bill of materials, with consistency checks across graphs, packages and bills of materials (Sections~\ref{sec:consistency} and~\ref{sec:cbom}), and a relation of the model to the four motivations above (Section~\ref{sec:discussion}).
\end{enumerate}

\section{A Practical Example}
\label{sec:example}

Three well-documented cases show that the failing element is often not the algorithm. Table~\ref{tab:cases} summarizes them in the terms of this paper.

\paragraph{Predictable keys from a removed entropy source.}
In 2008 it was reported that the OpenSSL package distributed with Debian and derived distributions had a predictable random number generator, caused by a change that removed a source of entropy~\cite{dsa1571}. The affected systems generated keys from a very small set of possible values, so keys could be enumerated. The algorithms (for example RSA and DSA) were unchanged and correct. The failing artifact was the entropy on which key generation depended, introduced at implementation time through a change to the software; every artifact that used the affected keys inherited the weakness.

\paragraph{Weak keys from low entropy at generation time.}
Later work scanned public network devices and found widespread weak keys, traced to insufficient entropy when devices generated keys, which typically happens early after boot~\cite{heninger12}. Related work found shared factors among public RSA keys collected from the Internet~\cite{lenstra12}. The cause is again a dependent artifact, entropy, at a particular lifecycle phase: onboarding and provisioning.

\paragraph{A back door in a standardized generator.}
The Dual\_EC\_DRBG random bit generator was standardized, and its design admits a back door~\cite{bernstein16}; its use was shown to be practically exploitable in TLS implementations~\cite{checkoway14}. Here the weakness lay in a standardized algorithm used as a dependency, and in the trust placed in its parameters.

\begin{table}[t]
\caption{The cases in the terms of this paper.}
\label{tab:cases}
\small
\begin{tabular}{@{}p{1.7cm} p{2.9cm} p{2.9cm}@{}}
\toprule
Case & Failing artifact & Phase \\
\midrule
Debian OpenSSL~\cite{dsa1571} & Entropy, in an implementation & Implementation time \\
Weak device keys~\cite{heninger12} & Entropy, at key generation & Onboarding, provisioning \\
Dual\_EC~\cite{checkoway14} & Generator standardized and used as a dependency & Design and standardization \\
\bottomrule
\end{tabular}
\end{table}

In each case the primitive in use was not broken as a mathematical object. The failure lay in a dependent artifact (an entropy source, a generator) and in how it was composed, implemented, configured and provisioned. This is the situation the paper addresses.

\section{Overview of Our Approach}

\begin{figure*}[t]
\centering
\begin{tikzpicture}[
  box/.style={draw, rounded corners=2pt, minimum width=2.9cm, minimum height=0.9cm, align=center, font=\footnotesize},
  arr/.style={-{Stealth[length=2mm]}, thick},
  node distance=0.5cm]
  \node[box] (g)  at (0,0)    {Goals};
  \node[box] (h)  at (3.4,0)  {Hardness problems\\and assumptions};
  \node[box] (a)  at (6.8,0)  {Algorithm};
  \node[box] (p)  at (10.2,0) {Protocol};
  \node[box] (c)  at (13.6,0) {Ciphersuite};
  \node[box] (cf) at (13.6,-1.7) {Configuration};
  \node[box] (im) at (10.2,-1.7) {Implementation};
  \node[box] (pr) at (6.8,-1.7)  {Provider-side\\configuration};
  \node[box] (de) at (3.4,-1.7)  {Deployer-side\\configuration};
  \node[box] (co) at (0,-1.7)    {Consumer-side\\configuration};
  \draw[arr] (g) -- (h);
  \draw[arr] (h) -- (a);
  \draw[arr] (a) -- (p);
  \draw[arr] (p) -- (c);
  \draw[arr] (c) -- (cf);
  \draw[arr] (cf) -- (im);
  \draw[arr] (im) -- (pr);
  \draw[arr] (pr) -- (de);
  \draw[arr] (de) -- (co);
  \begin{scope}[on background layer]
    \node[draw, dashed, rounded corners=4pt, inner sep=0.25cm, fit=(g)(co)(c)(cf)] (frame) {};
  \end{scope}
  \node[draw, rounded corners=2pt, align=center, font=\footnotesize, text width=15cm, below=0.8cm of frame] (dep)
    {\textbf{Dependent artifacts:} entropy sources and entropy; configurations; other software; firmware and hardware; trusted components; other cryptosystems; other cryptography artifacts; compliance policies; export policies; AI models, if any};
  \draw[arr, dashed] (dep) -- node[right, font=\scriptsize]{all artifacts depend on} (frame);
\end{tikzpicture}
\caption{Cryptography artifacts, in the order of Section~\ref{sec:facets}, and the dependent artifacts on which all of them rely.}
\Description{Two rows of boxes: goals, hardness problems, algorithm, protocol and ciphersuite on the top row, then configuration, implementation, provider, deployer and consumer configuration on the bottom row, enclosed in a dashed frame; a box of dependent artifacts below points to the frame.}
\label{fig:overview}
\end{figure*}
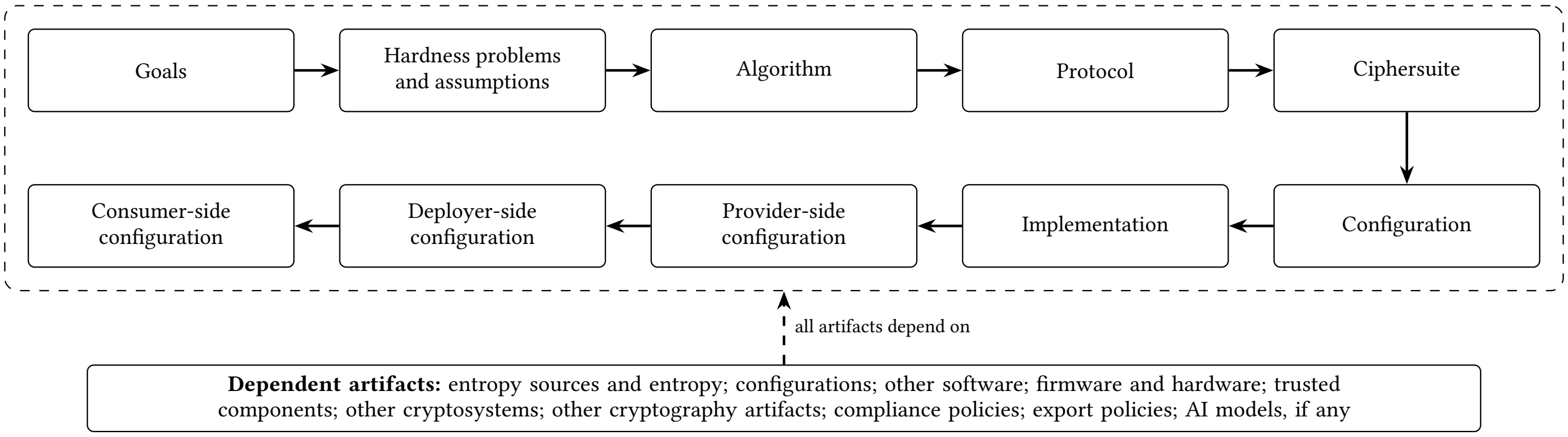

Figure~\ref{fig:overview} summarizes the model. Artifacts form a chain from goals and hardness problems, through algorithm, protocol and ciphersuite, to configuration, implementation, and the provider-side, deployer-side and consumer-side configurations. All of them depend on other artifacts. The model has five parts:
\begin{enumerate}
  \item \emph{what the artifacts are}, and which artifacts they depend on (Section~\ref{sec:artifacts});
  \item \emph{what describes an artifact}: twelve facets and nine further aspects (Section~\ref{sec:facets});
  \item \emph{how its structure is represented}: eight graphs (Section~\ref{sec:graphs});
  \item \emph{how it behaves over time}: the lifecycle, states and operational requirements (Sections~\ref{sec:lifecycle} and~\ref{sec:ops});
  \item \emph{how it is packaged}: files with queryable metadata (Section~\ref{sec:package}).
\end{enumerate}
Section~\ref{sec:impl} then covers implementation practice. As a running example we use a hybrid TLS~1.3 ciphersuite, introduced in Section~\ref{sec:facets} and drawn in Section~\ref{sec:hybrid}.

\section{Cryptography Artifacts and Their Dependencies}
\label{sec:artifacts}

\subsection{Artifacts}
\label{sec:kinds}
We distinguish the following kinds of cryptography artifact, each of which can have configurations at its own level.
\begin{itemize}
  \item A \emph{primitive} is a basic cryptographic construct, such as encryption, a hash function, a signature, or a key-encapsulation mechanism, defined by what it is to achieve and by the hard problems it rests on.
  \item An \emph{algorithm} is a specific realization of a primitive, such as ML-KEM or X25519 for key establishment, or AES for encryption.
  \item A \emph{protocol} is used by a process to carry out cryptographic operations, such as the TLS~1.3 handshake. It has a dependency graph and an interaction graph describing how it is used.
  \item A \emph{ciphersuite} composes several algorithms, protocols and other protocols, such as TLS\_AES\_256\_GCM\_SHA384.
  \item An \emph{implementation} realizes elements of the above in hardware, firmware or software, such as a cryptographic library.
  \item A \emph{configuration} fixes the choices available at a level, for example which versions, groups and ciphersuites are enabled.
\end{itemize}
\emph{Composed artifacts} are those made of several other artifacts: ciphersuites; hybrid cryptography, in which more than one algorithm is combined, for example a classical and a post-quantum key exchange; and distributed cryptography artifacts, in which protocols and ciphersuites are used together by several parties, for example a TLS client and server. Table~\ref{tab:kinds} gives an example of each kind in the running example.

\begin{table}[t]
\caption{Kinds of artifact, with examples.}
\label{tab:kinds}
\small
\begin{tabular}{@{}p{2.2cm} p{5.4cm}@{}}
\toprule
Kind & Example \\
\midrule
Primitive & Key encapsulation; authenticated encryption \\
Algorithm & ML-KEM-768~\cite{fips203}; X25519~\cite{rfc7748}; AES-256-GCM~\cite{sp80038d} \\
Protocol & TLS~1.3 handshake and record protocol~\cite{rfc8446} \\
Ciphersuite & TLS\_AES\_256\_GCM\_SHA384 with a hybrid key exchange \\
Implementation & A validated cryptographic library on a given platform \\
Configuration & Enabled versions, groups and ciphersuites \\
Hybrid & Classical and post-quantum key exchange combined~\cite{hybriddesign} \\
Distributed & A TLS client and server together \\
\bottomrule
\end{tabular}
\end{table}

\subsection{Dependent artifacts}
\label{sec:dependents}
Cryptography artifacts depend on other elements, which we treat as artifacts in their own right (Table~\ref{tab:deps}).
\begin{itemize}
  \item \emph{Entropy sources and entropy}, and their configurations (Section~\ref{sec:entropy}).
  \item \emph{Other software}, and \emph{firmware and hardware elements}: the operating system, compilers and libraries; processors, secure elements and firmware that execute or protect cryptographic operations.
  \item \emph{Trusted components}: components that are trusted to behave correctly, such as hardware security modules, trusted platform modules or roots of trust.
  \item \emph{Other cryptosystems and other cryptography artifacts}: for example the public-key infrastructure that certifies keys, or a key-wrapping scheme that protects another artifact's secrets.
  \item \emph{Compliance policies and export policies}: policies that restrict which algorithms and key lengths may be used, and in which jurisdictions an artifact may be made available~\cite{fips1403,wassenaar}.
  \item \emph{AI models, if any}: models on which an artifact relies or by which it is analyzed.
\end{itemize}

\begin{table}[t]
\caption{Dependent artifacts and examples.}
\label{tab:deps}
\small
\begin{tabular}{@{}p{2.4cm} p{5.2cm}@{}}
\toprule
Dependent artifact & Example \\
\midrule
Entropy source & A hardware noise source; operating-system randomness \\
Software & Operating system; library; compiler \\
Firmware, hardware & Processor instructions for randomness; secure element \\
Trusted component & Hardware security module; root of trust \\
Other cryptosystem & Public-key infrastructure; key wrapping \\
Compliance policy & Approved-algorithm lists of a validation scheme \\
Export policy & Controls on information-security items \\
AI model & A model used in cryptanalysis \\
\bottomrule
\end{tabular}
\end{table}

\subsection{Entropy sources and verifiable randomness}
\label{sec:entropy}

Entropy is the dependent artifact on which almost every other artifact rests, since keys, nonces and many protocol values are generated from it. We treat it in detail.

\paragraph{Structure of an entropy source.}
Following NIST~\cite{sp80090b,sp80090a,sp80090c}, we distinguish a \emph{noise source}, which produces unpredictable output from a physical or non-physical process; optional \emph{conditioning}, which processes that output; \emph{health tests}, which run during operation to detect failure of the source; and a \emph{deterministic random bit generator} (DRBG), which expands seed material into the random bits that applications use. Each of these is an artifact with its own configuration, implementation and lifecycle, and the whole is a composition (graph 4 or graph 8 of Section~\ref{sec:graphs}, depending on the view).

\paragraph{Entropy in the twelve facets.}
Entropy appears in facet 3 as an assumption: an algorithm that generates keys assumes that its random inputs are unpredictable to the adversary. It appears in the supply chain and deployment graphs as an implementation and a dependency. In facets 9--11 it appears as configuration: where the system obtains entropy, how it is seeded, and whether it can be reseeded. In facet 12 it appears as a precondition of the start state: the generator is seeded before any key is generated.

\paragraph{Entropy in the lifecycle.}
Table~\ref{tab:entropylife} follows an entropy source through the lifecycle phases of Section~\ref{sec:lifecycle}. The cases of Section~\ref{sec:example} correspond to rows of this table.

\begin{table*}[t]
\caption{An entropy source across the lifecycle.}
\label{tab:entropylife}
\small
\begin{tabular}{@{}p{3.0cm} p{6.2cm} p{7.4cm}@{}}
\toprule
Phase & What happens to the entropy source & Concern \\
\midrule
Design and standardization & A source and generator are specified and standardized & The design must not admit a back door~\cite{bernstein16} \\
Implementation & The source and generator are implemented in hardware, firmware or software & A change can remove or reduce entropy~\cite{dsa1571} \\
Configuration & Provider, deployer and consumer configure sources, seeding and reseeding & Configuration must not select a weaker source \\
Onboarding, provisioning & The source is provisioned for the artifact; the generator is seeded & Key generation before sufficient entropy is available~\cite{heninger12} \\
Runtime & Health tests run; the generator is reseeded as needed & Failure of the source must be detected \\
Update & The source, generator or configuration is updated & An update may weaken or strengthen the source \\
Offboarding & The generator state is erased & Leftover state must not reveal later output \\
\bottomrule
\end{tabular}
\end{table*}

\paragraph{Security states of entropy.}
The security states of Section~\ref{sec:lifecycle} apply to entropy: \emph{secure entropy}, \emph{weak entropy}, \emph{weakened entropy}, \emph{compromised entropy}, and so on. In the Debian case the entropy became weakened by an implementation change, and the secrets generated from it, and the artifacts that used those secrets, became weakened in turn.

\paragraph{Verifiable entropy.}
Can the entropy of a source be verified? The output of a source cannot by itself prove how much entropy it contains; NIST therefore assesses the design and the claimed entropy of a source, estimates it statistically from samples, and requires health tests during operation~\cite{sp80090b}. We use \emph{verifiable entropy} for the evidence that supports the entropy assumption of facet 3: documentation of the source and conditioning, the entropy assessment, the results of health tests at runtime, and the validation of the source and generator under a validation program~\cite{cmvp}. This evidence is part of what an audit examines (Section~\ref{sec:ops}). It is evidence for the assumption, not a proof, and the assumption remains an assumption in the graphs.

\paragraph{Verifiable randomness.}
A different question is whether a random value, once produced, can be verified by others. Cryptography offers several such constructions. A \emph{verifiable random function} produces a pseudorandom output together with a proof that the output was computed correctly from a given key and input~\cite{micali99}; it is standardized by the IETF~\cite{rfc9381}. A \emph{randomness beacon} publishes random values at regular intervals, so that anyone can use and check them~\cite{rabin83}. A \emph{verifiable delay function} takes a prescribed time to compute and is quickly verified, which can be used to make a public random value resistant to bias~\cite{boneh18}. For a cryptography artifact, a verifiable-randomness mechanism is another dependent artifact, with its own goals, hardness assumptions, implementation and lifecycle.

\paragraph{Randomness must not be observable.}
The principle of Section~\ref{sec:ops} applies in full: randomness used for secrets must never be observable, logged or recorded, at any privilege level, in whole or in part. A verifiable-randomness mechanism that is meant to be public is, by design, for values that are not secret.

\section{Anatomy of a Cryptography Artifact: Twelve Facets}
\label{sec:facets}

Table~\ref{tab:facets} lists the twelve facets with which we describe an artifact, the graph, if any, that each contributes to, and an example from the running example: a TLS~1.3 ciphersuite with a hybrid key exchange combining X25519 and ML-KEM-768. The configuration of the example is illustrative.

\paragraph{Facets 1--3: what is wanted and what it rests on.}
The goals state what the artifact is meant to achieve, for example confidentiality, integrity, authenticity, forward security or a form of anonymity. The hard problems are the computational or information-theoretic problems, rooted in mathematics and complexity theory, on which the goals rest. The assumptions cover entropy sources, entropy and other primitives that the artifact takes for granted. Together they say what could be lost if an assumption fails. Facet 7 applies configuration to the ciphersuite or to the elements of facets 1--3: for example, choosing a parameter set fixes the configured hard problem.

\paragraph{Facets 4--6: what is built.}
The algorithm, the protocol and the ciphersuite are the successive levels of composition. The protocol is used by a process to carry out cryptographic operations; the ciphersuite composes algorithms, protocols and other protocols.

\paragraph{Facets 7--11: how it is configured, implemented and delivered.}
The configuration (7) fixes choices. The implementation (8) realizes facets 1--4 together or as a composition, in hardware, firmware and software. The provider configures it for compliance and policies before making it available (9); the deployer configures what the provider made available (10); and the consumer configures the deployed artifact before, during or after use (11). Each step can narrow, but should not widen, what the previous one permitted.

\paragraph{Facet 12: preconditions and postconditions.}
For each operational state of the lifecycle (Section~\ref{sec:states}), the artifact has a pair of conditions that must hold on entering and on leaving it.

\begin{table*}[t]
\caption{The twelve facets of a cryptography artifact, with an example from a hybrid TLS~1.3 ciphersuite.}
\label{tab:facets}
\small
\setlength{\tabcolsep}{3pt}
\begin{tabular}{@{}r p{2.2cm} p{4.4cm} p{5.6cm} p{3.2cm}@{}}
\toprule
\# & Facet & What it captures & Example & Contributes to \\
\midrule
1 & Goals & What the algorithm, protocol or ciphersuite under design, analysis or modification is meant to achieve, such as confidentiality, integrity, authenticity, forward security or a form of anonymity & Confidentiality and integrity of application data; authenticity of the server; forward security & Goals graph \\
2 & Hard problems & Computational or information-theoretic hard problems, rooted in mathematics and complexity theory & Elliptic-curve Diffie--Hellman on Curve25519; the lattice problem underlying ML-KEM & Hardness assumptions graph \\
3 & Assumptions & What is assumed about entropy sources and entropy, and about other mathematical and cryptographic primitives & The random bit generator provides unpredictable key material; the hash function and block cipher behave as assumed & Threat and trust assumptions graphs \\
4 & Algorithm & The cryptographic algorithm & X25519; ML-KEM-768; HKDF; AES-256-GCM & Composition graph of a primitive \\
5 & Protocol & The protocol that a process uses to carry out cryptographic operations & The TLS~1.3 handshake and record protocol & Dependency graph; interaction graph \\
6 & Ciphersuite & A composition of algorithms, cryptographic protocols and other protocols & AES-256-GCM with SHA-384 and a hybrid key exchange & Composition graph; dependency graph \\
7 & Configuration & Choices made for the ciphersuite or for the cryptographic elements of facets 1--3 & Enabled protocol versions, key-exchange groups and ciphersuites & Dependency graph \\
8 & Implementation & Realization of facets 1--4, individually or composed, in hardware, firmware and software & A cryptographic library, the operating system and processor it runs on & Supply chain graph \\
9 & Provider-side configuration & Configuration of the implementation by the supplier, to meet compliance requirements and policies, before release & Approved-mode build; legacy algorithms disabled by default & Dependency graph; supply chain graph \\
10 & Deployer-side configuration & Configuration by the deployer of the artifact that the provider releases & Server-side list of groups and ciphersuites & Deployment dependency graph \\
11 & Consumer-side configuration & Configuration by the consumer of the deployed artifact before, during or after use & Client-side settings and policy & Deployment dependency graph \\
12 & Preconditions and postconditions & One pair for each operational state of the lifecycle & Start: generator seeded, self-tests passed. Stop: session secrets erased & Lifecycle (Section~\ref{sec:lifecycle}) \\
\bottomrule
\end{tabular}
\end{table*}

\subsection{Further aspects}
\label{sec:aspects}
The twelve facets say what an artifact is and how it is configured. Nine further aspects record where the artifact comes from, what assurance exists for it, and how well suited it is to composition, agility, hybrid use, and the post-quantum and AI settings. Table~\ref{tab:aspects} lists them.

\paragraph{Origin and assurance.}
Four aspects record the history of the artifact: how it was designed, developed and validated; the identities of its designers, validators, implementors and testers; the results of its testing; and the policies that were applied to it. These records make the artifact auditable (Section~\ref{sec:ops}): an auditor can ask who designed, implemented, validated and tested it, what the tests showed, and under which policies it was built, configured and deployed. The identities also support the trust assumptions of graph 2, since trust is placed in parties as well as in components. The policies applied include the compliance and export policies of Section~\ref{sec:dependents} and the configurations that enforce them (facets 9--11).

\paragraph{Fitness.}
Five aspects record how fit the artifact is for particular uses.
\begin{itemize}
  \item \emph{Composability}: whether the artifact can be composed with others, the requirements that must hold for it to be composed without losing its goals, and the elements and artifacts it is composed with. Composition frameworks state such requirements formally~\cite{canetti01}; the composition graphs (graphs 4, 5 and 7) record the composing elements.
  \item \emph{Agility}: whether the artifact is agile, or useful in cryptographically agile contexts, meaning that it can be replaced or reconfigured without changing the artifacts that depend on it.
  \item \emph{Hybrid use}: whether the artifact is itself a hybrid construction, or can be composed into one~\cite{hybriddesign}.
  \item \emph{Quantum safety}: whether the artifact is quantum-safe, that is, whether the hard problems it rests on (graph 3) are believed to resist quantum attack. For a composed artifact this is recorded per component: the elliptic-curve problem behind X25519 can be solved by a sufficiently large quantum computer~\cite{shor97}, whereas ML-KEM is a standardized post-quantum algorithm~\cite{fips203}.
  \item \emph{AI-adversarial cryptanalysis}: the recorded state of cryptanalysis using AI against the artifact, including known attacks and results, with the date of the record~\cite{gohr19}. This is the evidence that the hardness phase of the lifecycle (Section~\ref{sec:lifecycle}) keeps under review.
\end{itemize}

\begin{table*}[t]
\caption{Nine further aspects of a cryptography artifact, with examples from the hybrid TLS~1.3 ciphersuite.}
\label{tab:aspects}
\small
\setlength{\tabcolsep}{3pt}
\begin{tabular}{@{}p{3.0cm} p{4.6cm} p{5.6cm} p{3.4cm}@{}}
\toprule
Aspect & What it records & Example & Connects to \\
\midrule
Design, development, validation & How the artifact was designed, developed and validated & Standardization record of the algorithms; validation certificate of the library & Lifecycle before release; implementation time \\
Identities & Designers, validators, implementors and testers & Algorithm designers; validation laboratory; library vendor; test team & Trust assumptions (graph 2); auditability \\
Test results & Results of testing & Known-answer test and interoperability results of the library & Implementation time; start state \\
Policies applied & Policies under which the artifact was built, configured and deployed & Approved-mode configuration; export-control classification & Facets 9--11; compliance and export policies \\
Composability & Whether it is composable; the requirements; the composing elements and artifacts & Key exchange composed with key derivation and record protection in TLS~1.3 & Graphs 4, 5 and 7 \\
Agility & Whether it is agile or useful in agile contexts & Group and ciphersuite chosen by configuration and replaceable & Update and being-migrated states \\
Hybrid use & Whether it is hybrid, or composable for hybrid use & Classical and post-quantum key exchange combined & Composition graphs \\
Quantum safety & Whether it is quantum-safe, per component & X25519: no; ML-KEM-768: designed to be & Hardness assumptions graph \\
AI-adversarial cryptanalysis & Recorded state of AI-based attacks against it & Published results of machine-learning attacks on each algorithm, with date & Hardness phase \\
\bottomrule
\end{tabular}
\end{table*}

\section{Graph Representations}
\label{sec:graphs}

We propose graphs to represent the structure of cryptography artifacts, in addition to control flow and data flow graphs for cryptographic primitives. Control flow and data flow graphs show how a primitive executes and how data moves through it; the eight graphs below show what the artifact is for, what it rests on, what it is made of and what it depends on. Table~\ref{tab:graphs} defines the eight graphs by their nodes and directed edges.

\begin{table*}[t]
\caption{The eight graph representations: nodes and directed edges.}
\label{tab:graphs}
\small
\begin{tabular}{@{}r p{2.6cm} p{5.6cm} p{3.2cm} p{4.6cm}@{}}
\toprule
\# & Graph & Nodes & Edges & Represents \\
\midrule
1 & Goals & Goals and subgoals of a primitive & Relationship between a goal and a subgoal & What the primitive is to achieve \\
2 & Threat and trust assumptions & Threats; trust assumptions; auditability assumptions & Applies-to relationship between an assumption or threat and a goal or component & What is assumed about adversaries and trusted parts \\
3 & Hardness assumptions & Goals, subgoals, hard problems, configured hard problems, ``hard problems yet to be determined'' & Relationship between a goal or subgoal and the hard problem it rests on & Which hard problem supports which goal \\
4 & Primitive composition & Elements of graphs 1--3 and other mathematical elements & Composed-of & How a primitive is built \\
5 & Protocol composition & Primitives, algorithms and other protocols that compose a protocol & Composed-of; depends-on & How a protocol is built \\
6 & Protocol interaction & Parties and processes that use the protocol & Interaction between parties & How the protocol is used \\
7 & Ciphersuite composition & Algorithms, protocols and other protocols & Composed-of; the dependency graph is derived from it & What makes up a ciphersuite \\
8 & Operational deployment & Dependent elements: hardware, firmware, software, entropy sources, trusted components, policies & Depends-on & What the artifact depends on in operation \\
\bottomrule
\end{tabular}
\end{table*}

\subsection{Goals, assumptions and hardness (graphs 1--3)}
\begin{figure*}[t]
\centering
\begin{tikzpicture}[
  n/.style={draw, rounded corners=2pt, minimum width=3.4cm, minimum height=0.8cm, align=center, font=\footnotesize},
  tbd/.style={n, dashed},
  arr/.style={-{Stealth[length=2mm]}, thick}]
  \node[n] (g1) at (0,0)    {Goal: confidentiality\\of session keys};
  \node[n] (g2) at (5,0)    {Goal: forward security};
  \node[n] (sg) at (2.5,-1.7) {Subgoal: secrecy of the\\hybrid key exchange};
  \node[n] (p1) at (-0.5,-3.5) {Hard problem: elliptic-curve\\Diffie--Hellman on Curve25519};
  \node[n] (p2) at (5.5,-3.5) {Configured hard problem: lattice\\problem of ML-KEM-768};
  \node[tbd] (p3) at (11,-3.5) {Hard problem yet to be determined};
  \draw[arr] (g1) -- (sg);
  \draw[arr] (g2) -- (sg);
  \draw[arr] (sg) -- (p1);
  \draw[arr] (sg) -- (p2);
  \draw[arr, dashed] (g2) to[bend left=15] (p3);
\end{tikzpicture}
\caption{A fragment of a hardness assumptions graph (graph 3) for the hybrid key exchange. The dashed node is a hard problem yet to be determined; the example is illustrative.}
\Description{Two goals, confidentiality of session keys and forward security, point to a subgoal, secrecy of the hybrid key exchange, which points to two hard problems: elliptic-curve Diffie-Hellman on Curve25519, and the lattice problem of ML-KEM-768. A dashed node, a hard problem yet to be determined, is linked from forward security.}
\label{fig:hardness}
\end{figure*}
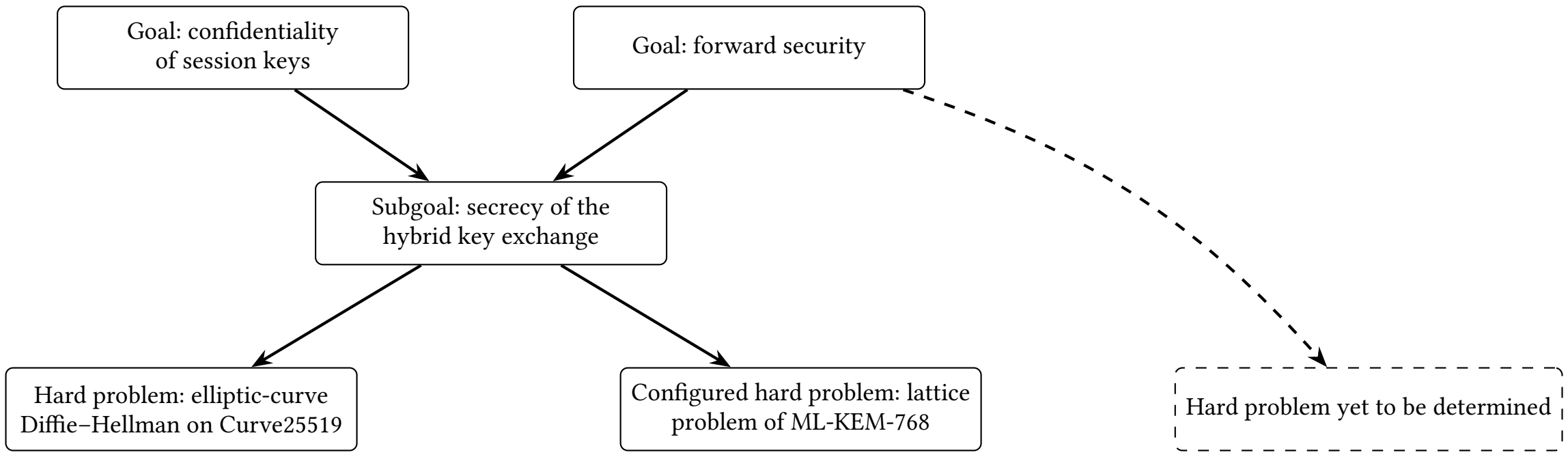

The goals graph breaks a goal into subgoals; for example, the goals of a TLS key exchange include confidentiality of the session keys and forward security, which in turn depend on the secrecy of the exchanged key material. The threat and trust assumptions graphs record what is assumed about the adversary and about the parts that are trusted; auditability assumptions (Section~\ref{sec:ops}) belong here as well. The hardness assumptions graph connects goals and subgoals to the hard problems they rest on, to \emph{configured} hard problems (a hard problem with a chosen parameter set), and to \emph{hard problems yet to be determined}, a placeholder for a goal whose supporting problem is not yet known. Figure~\ref{fig:hardness} shows a fragment for the running example. A hybrid construction is intended to remain secure as long as at least one of its component problems remains hard~\cite{hybriddesign}; the graph shows both.

\subsection{Composition graphs (graphs 4, 5 and 7)}
A primitive is composed from the elements of graphs 1--3 and from other mathematical elements, for example the group or lattice over which an algorithm operates. A protocol is composed of primitives, algorithms and other protocols; the TLS handshake uses key exchange, key derivation and authentication. A ciphersuite is composed of algorithms, protocols and other protocols, and its dependency graph follows from its composition graph (Figure~\ref{fig:hybrid} in Section~\ref{sec:hybrid}).

\subsection{Interaction and deployment (graphs 6 and 8)}
The protocol interaction graph shows how a protocol is to be used: which parties start it, in what order they interact, and how the cryptographic operations fit into that use. The operational deployment graph shows the dependent elements of a running deployment: the library, the operating system, the hardware and firmware, the entropy source, trusted components and the policies that apply. Configurations by the provider, the deployer and the consumer add to it, and implementations form a supply chain graph over hardware, firmware and software.

\subsection{Dependency, supply chain and deployment graphs}
Beyond the eight graphs, a protocol has a dependency graph and an interaction graph; a ciphersuite has a composition graph and, based on it, a dependency graph; configurations add to the dependency graph; implementations form a supply chain graph over hardware, firmware and software; provider-side configuration adds to the dependency and supply chain graphs; and deployment gives a deployment dependency graph (Table~\ref{tab:facets}).

\subsection{Consistency across graphs}
\label{sec:consistency}
The graphs describe one artifact from different sides, so they must agree. We check, for example, that:
\begin{itemize}
  \item every hard problem and configured hard problem used by the composition graph of a primitive appears in the hardness assumptions graph, and every such node is reachable from a goal in the goals graph;
  \item every assumption in the threat and trust assumptions graph applies to a node that exists in the graphs it refers to;
  \item every element of a ciphersuite composition graph appears in the operational deployment graph and, for an implemented artifact, in the supply chain graph;
  \item every dependency of the deployment graph has a corresponding artifact with a lifecycle and security state (Section~\ref{sec:lifecycle}).
\end{itemize}
A violation indicates a missing or undocumented element. The same checks extend to the files of a package and to its bill of materials (Section~\ref{sec:cbom}). For example, a random bit generator that appears in the deployment graph but not in the assumptions graph indicates an entropy assumption that has not been stated.

\section{Lifecycle of a Cryptography Artifact}
\label{sec:lifecycle}

\subsection{Phases}
An artifact passes through phases, each with its own concerns. We distinguish: hardness, trust, design time, composition time, implementation time, configuration time, deployment time, onboarding and offboarding time, runtime, and update time. Table~\ref{tab:phaselist} explains each phase and gives an example. Table~\ref{tab:phases} lists the activities of the lifecycle, which include design, analysis, testing, standardization (where there is one), public verification and validation, finalization, the different types of configuration of Section~\ref{sec:facets}, compliance with export control at each level and in each state, deployment, onboarding, provisioning of entropy sources and of other primitives the artifact needs, runtime operations, offboarding and undeployment.

\begin{table*}[t]
\caption{Lifecycle phases, with examples.}
\label{tab:phaselist}
\small
\begin{tabular}{@{}p{2.8cm} p{7.0cm} p{6.8cm}@{}}
\toprule
Phase & Meaning & Example \\
\midrule
Hardness & The period over which the hard problems an artifact rests on are established and kept under review & A new attack changes the confidence in a hard problem; a parameter set is revised \\
Trust & The period over which trust in components and parties is established and kept & A root of trust is certified; trust in a component is withdrawn \\
Design time & The artifact is designed, analyzed and tested & A protocol and its security analysis \\
Composition time & Artifacts are composed into larger ones & Combining a classical and a post-quantum key exchange \\
Implementation time & The artifact is implemented in hardware, firmware or software & A library implements the ciphersuite \\
Configuration time & Configurations are set by provider, deployer and consumer & Enabling the hybrid group on a server \\
Deployment time & The artifact is made available in a deployment, subject to compliance and export control & A validated build is deployed \\
Onboarding, offboarding & The artifact and its dependencies are brought into, and removed from, service; entropy sources are provisioned & A new device is provisioned and its generator seeded \\
Runtime & The artifact operates & Handshakes are performed \\
Update time & The artifact, a dependency or a configuration is changed & A library is patched; a ciphersuite is replaced \\
\bottomrule
\end{tabular}
\end{table*}

\begin{table}[t]
\caption{Lifecycle activities.}
\label{tab:phases}
\small
\begin{tabular}{@{}p{2.3cm} p{5.3cm}@{}}
\toprule
Stage & Activities \\
\midrule
Before release & Design; analysis; testing; standardization process, if any; public verification and validation; finalization \\
Configuration & The configurations of facets 7, 9, 10 and 11; export-control compliance at each level and in each state \\
Introduction & Deployment; onboarding; provisioning of entropy sources and of other primitives the artifact needs \\
In service & Runtime operations; update \\
Withdrawal & Offboarding; undeployment \\
\bottomrule
\end{tabular}
\end{table}

\subsection{Secrets}
Separately from the artifact, the lifecycle of the secrets it uses comprises their secure generation, communication or transfer, management, and deletion. \emph{Generation} depends on entropy (Section~\ref{sec:entropy}). \emph{Communication or transfer} moves a secret between parties or components, for instance by key establishment or key wrapping. \emph{Management} covers storage, use, backup and replacement over the secret's lifetime. \emph{Deletion} destroys the secret and any copy. NIST key-management guidance describes similar states of a key, such as pre-activation, active, deactivated, compromised and destroyed~\cite{sp80057}.

\subsection{Operational states}
\label{sec:states}
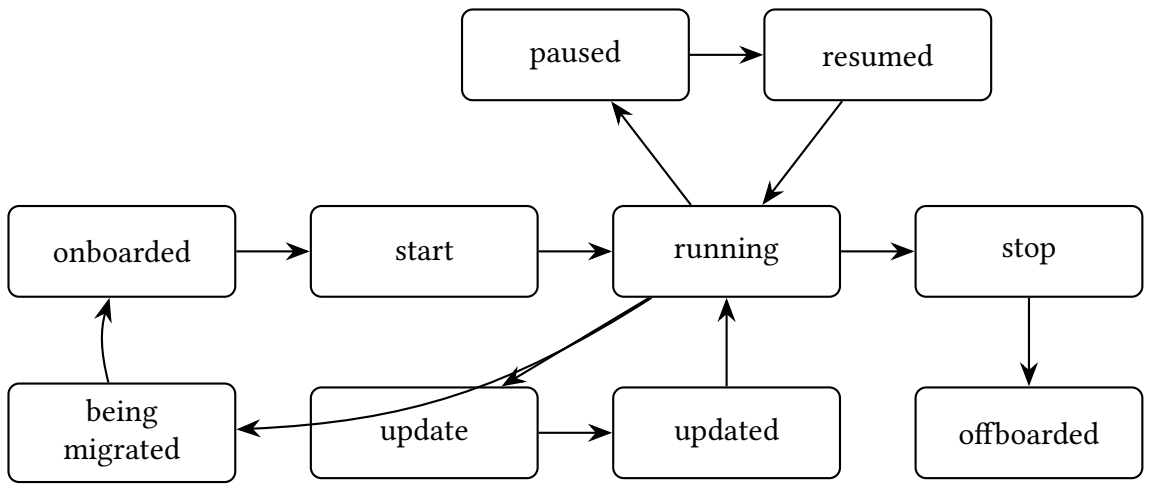
\begin{figure}[t]
\centering
\begin{tikzpicture}[
  st/.style={draw, rounded corners=2pt, minimum width=1.5cm, minimum height=0.6cm, align=center, font=\scriptsize},
  arr/.style={-{Stealth[length=1.6mm]}}]
  \node[st] (on)  at (0,0)     {onboarded};
  \node[st] (sta) at (2.0,0)   {start};
  \node[st] (run) at (4.0,0)   {running};
  \node[st] (stp) at (6.0,0)   {stop};
  \node[st] (off) at (6.0,-1.2) {offboarded};
  \node[st] (pau) at (3.0,1.3) {paused};
  \node[st] (res) at (5.0,1.3) {resumed};
  \node[st] (upd) at (2.0,-1.2) {update};
  \node[st] (upd2) at (4.0,-1.2) {updated};
  \node[st] (mig) at (0,-1.2)  {being\\migrated};
  \draw[arr] (on) -- (sta);
  \draw[arr] (sta) -- (run);
  \draw[arr] (run) -- (stp);
  \draw[arr] (stp) -- (off);
  \draw[arr] (run) -- (pau);
  \draw[arr] (pau) -- (res);
  \draw[arr] (res) -- (run);
  \draw[arr] (run) -- (upd);
  \draw[arr] (upd) -- (upd2);
  \draw[arr] (upd2) -- (run);
  \draw[arr] (run) to[bend left=15] (mig);
  \draw[arr] (mig) to[bend left=15] (on);
\end{tikzpicture}
\caption{Proposed transitions between operational states.}
\Description{States onboarded, start, running, stop and offboarded in sequence; running can go to paused then resumed and back, to update then updated and back, and to being migrated then onboarded.}
\label{fig:opstates}
\end{figure}

An artifact is in one of the operational states: start, running, stop, paused, resumed, update, updated, onboarded, offboarded, or being migrated. Table~\ref{tab:opstates} explains them with examples of preconditions and postconditions (facet 12), and Figure~\ref{fig:opstates} shows the transitions we propose between them. Each transition is gated by the preconditions of the state it enters and, on leaving a state, by its postconditions.

\begin{table*}[t]
\caption{Operational states, with example preconditions and postconditions (facet 12).}
\label{tab:opstates}
\small
\begin{tabular}{@{}p{2.2cm} p{5.0cm} p{4.6cm} p{4.6cm}@{}}
\toprule
State & Meaning & Example precondition & Example postcondition \\
\midrule
Onboarded & The artifact and its dependencies have been brought into service & Dependencies are available; entropy source provisioned & Artifact is registered with its configuration \\
Start & The artifact is starting & Generator seeded; self-tests passed & Ready to run \\
Running & The artifact performs its operations & Configuration is valid; dependencies are in an acceptable security state & Secrets used are protected \\
Paused, resumed & Operation is suspended and later continued & Secrets in memory remain protected while paused & State consistent when resumed \\
Stop & The artifact stops & In-flight operations are completed or aborted atomically & Session secrets erased \\
Update, updated & The artifact, a dependency or a configuration is being changed, and then has been changed & Update source is authentic; rollback is possible & New version is in a known security state \\
Being migrated & The artifact is being replaced or moved, for instance to another algorithm & Replacement is available and configured & No dependent artifact is left on the old one \\
Offboarded & The artifact is out of service & Dependents informed & Secrets deleted; entropy state erased \\
\bottomrule
\end{tabular}
\end{table*}

\subsection{Security states}
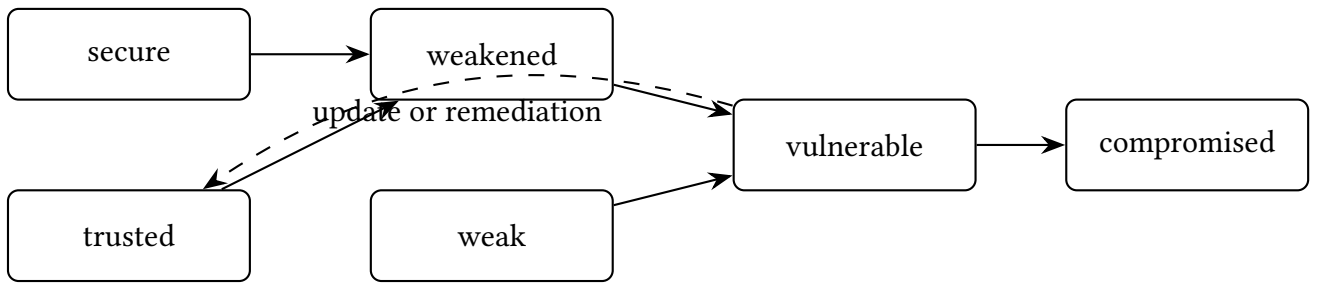
\begin{figure}[t]
\centering
\begin{tikzpicture}[
  st/.style={draw, rounded corners=2pt, minimum width=1.6cm, minimum height=0.6cm, align=center, font=\scriptsize},
  arr/.style={-{Stealth[length=1.6mm]}}]
  \node[st] (sec) at (0,0)    {secure};
  \node[st] (tru) at (0,-1.2) {trusted};
  \node[st] (wkd) at (2.4,0)  {weakened};
  \node[st] (wk)  at (2.4,-1.2) {weak};
  \node[st] (vul) at (4.8,-0.6) {vulnerable};
  \node[st] (cmp) at (7.0,-0.6) {compromised};
  \draw[arr] (sec) -- (wkd);
  \draw[arr] (tru) -- (wkd);
  \draw[arr] (wkd) -- (vul);
  \draw[arr] (wk) -- (vul);
  \draw[arr] (vul) -- (cmp);
  \draw[arr, dashed] (vul) to[bend right=25] node[below, font=\scriptsize]{update or remediation} (tru);
\end{tikzpicture}
\caption{Transitions between security states, adapted from the security state transitions of a network device~\cite{kundu2017securityanalyticsnetworkflow}; the dashed edge is a return after update or remediation.}
\Description{Secure and trusted lead to weakened; weakened and weak lead to vulnerable; vulnerable leads to compromised, or back to trusted after an update.}
\label{fig:secstates}
\end{figure}

Orthogonally, an artifact has a security state: secure, trusted, weak, vulnerable, weakened, or compromised. The notion of a security state, and of transitions between security states, follows earlier work on network devices~\cite{kundu2017securityanalyticsnetworkflow}: the security state of a device is derived from measures of its sensitivity, its vulnerability and its degree of compromise, and the security lifecycle of the device is modeled as a state diagram. In that diagram a device moves between protected and compromised states according to the analysis of its network flows; the arcs represent events such as data exfiltration while compromised, or remediation, such as reinstalling an application, that returns the device to a protected state. The values on its nodes are the degree of compromise, and they change with the applications installed on the device and with their network transactions. We adapt this notion to cryptography artifacts and to their dependencies, secrets and entropy. Each security state $x$ qualifies dependencies, secrets and entropy, giving $x$~dependencies, $x$~secrets and $x$~entropy; for example, \emph{weakened entropy} or \emph{compromised dependencies}. Table~\ref{tab:secstates} gives an informal reading of each state, and Figure~\ref{fig:secstates} shows the transitions between the security states of an artifact.

\begin{table}[t]
\caption{Security states: informal reading.}
\label{tab:secstates}
\small
\begin{tabular}{@{}p{1.9cm} p{5.7cm}@{}}
\toprule
State & Informal reading \\
\midrule
Secure & Meets its goals under its stated assumptions \\
Trusted & Is relied upon as correct, on the basis of trust assumptions \\
Weak & Provides less assurance than its goals require \\
Vulnerable & Has a known flaw that can be exploited \\
Weakened & Was secure, and has since been reduced in strength \\
Compromised & Has been successfully attacked or disclosed \\
\bottomrule
\end{tabular}
\end{table}

\subsection{Propagation along dependencies}
The security state of a dependent artifact carries to the artifacts that depend on it. If an entropy source is \emph{weakened}, the key generation that draws on it, and the secrets generated, are \emph{weakened} too, as the Debian case of Section~\ref{sec:example} shows: every key generated from the reduced entropy was weakened, and so was every artifact that used those keys. Propagation follows the dependency, supply chain and deployment dependency graphs, so the graphs can be used to list the artifacts that a change in one dependency affects. It runs in both directions between supply chain dependencies and cryptographic dependencies~\cite{kundu26quantum}. A weakness in a software or firmware component in the supply chain of an implementation propagates to the cryptographic artifacts that use that component; conversely, a weakened or broken cryptographic artifact, such as an algorithm that is superseded, propagates to the components and products in whose supply chain it appears.

\subsection{Preconditions and postconditions}
Facet 12 associates a pair of preconditions and postconditions with each operational state of the lifecycle (Table~\ref{tab:opstates}). Examples are the seeding of the generator before the start state, and the erasure of session secrets after the stop state.

\section{Operational Requirements, Auditability and Observability}
\label{sec:ops}

\subsection{Operational requirements}
Execution or operation of an artifact may carry requirements on space, time and entropy; a critical section for execution; atomic execution; space for secrets and sources of secrets; and similar requirements. Examples follow.
\begin{itemize}
  \item \emph{Space and time}: bounds on the memory and the time that an operation may use, for instance on a constrained device.
  \item \emph{Entropy}: the amount and availability of entropy that an operation needs, for instance at key generation.
  \item \emph{Critical section and atomic execution}: an operation that must not be interleaved or interrupted, for example the update of a counter used to form a nonce, or the replacement of a key.
  \item \emph{Secrets space and secrets sources}: the protected memory in which secrets are held, and the trusted places from which they are obtained.
\end{itemize}

\subsection{Auditability}
An artifact must be auditable, and auditability itself rests on assumptions (auditability assumptions). We place these in the threat and trust assumptions graph (Table~\ref{tab:graphs}, graph 2), so that they are visible like any other assumption. What can be audited includes configurations at each level, versions and updates, operational and security states, the evidence for entropy (Section~\ref{sec:entropy}), and compliance with policies. Examples of auditability assumptions are that the records of an audit cannot be altered by the party being audited, and that the auditor can access the configuration as it was at a given time. Secrets themselves are not audited by observing them.

\subsection{Observability}
The runtime of an artifact should be observable, at different security levels and for different purposes, such as testing and debugging. One principle is absolute: \emph{no level of observability, including the highest privilege level, may allow a secret, any processing that involves a secret, or any information about either, even partial information that could enable a side channel, to be observed, logged, inspected or recorded.} Side channels through timing are a well-known example~\cite{kocher96}.

In practice this means that observability is designed in levels. A level for testing or debugging may expose, for example, operational states, configuration identifiers, versions and error classes, but no level exposes secrets or anything derived from them, including intermediate values of operations on secrets, or timing and other measurements that could leak them. A debugging mode does not relax this: debugging facilities that would reveal a secret are not provided, even to the highest privilege level.

\section{Artifact Packaging}
\label{sec:package}

Each cryptography artifact is organized as a regular package: a set of files that carry the information about the artifact. Each package also contains metadata that can be queried. As with software packages, the package is the unit that is stored, versioned, exchanged and examined. A package describes any kind of artifact of Section~\ref{sec:artifacts}, including a dependent artifact such as an entropy source. In keeping with Section~\ref{sec:ops}, a package holds information about an artifact and never its secrets.

\subsection{Package contents}
Table~\ref{tab:package} lists the groups of files in a package and the part of the model each carries. The file formats and names are left open; the layout is illustrative.

\begin{table}[t]
\caption{Illustrative contents of an artifact package.}
\label{tab:package}
\small
\begin{tabular}{@{}p{2.1cm} p{5.5cm}@{}}
\toprule
File group & Information \\
\midrule
Description & Kind of artifact; goals, hard problems and assumptions (facets 1--3) \\
Specification & Algorithm, protocol and ciphersuite definitions (facets 4--6) \\
Graphs & The graphs of Section~\ref{sec:graphs} for the artifact \\
Configurations & Configuration, provider-side, deployer-side and consumer-side (facets 7, 9--11) \\
Implementation & The implementation and its supply chain (facet 8), for example as a bill of materials \\
Lifecycle & Lifecycle phase, operational and security state, preconditions and postconditions (facet 12) \\
Provenance and assurance & Design, development and validation; identities; test results; policies applied \\
Fitness & Composability and its requirements; agility; hybrid use; quantum safety; AI-adversarial cryptanalysis \\
Dependencies & References to the packages of the dependent artifacts \\
Audit evidence & Auditability assumptions and the evidence for them, including the evidence for entropy \\
\bottomrule
\end{tabular}
\end{table}

\subsection{Queryable metadata}
The metadata of a package summarizes its files in a form that can be queried without opening them. It identifies the artifact (name, version, kind), gives the values of the facets and further aspects (for example the algorithms used and whether it is quantum-safe), lists its dependencies, and states its lifecycle phase, operational state and security state. Part of this metadata, namely the assets and their dependencies, can be carried in an existing format such as a cryptographic bill of materials~\cite{cyclonedx} (Section~\ref{sec:cbom}). Table~\ref{tab:queries} gives examples of queries over the metadata of many packages and the motivation each serves.

\begin{table}[t]
\caption{Example queries over package metadata.}
\label{tab:queries}
\small
\begin{tabular}{@{}p{4.3cm} p{3.3cm}@{}}
\toprule
Query & Serves \\
\midrule
Which packages use a given algorithm, or are not quantum-safe? & Migration to post-quantum cryptography \\
Which packages depend on a given entropy source, and which are in a weakened state? & Propagation of security states \\
Which packages are agile, or composable for hybrid use? & Cryptographic agility \\
Who validated a package, and under which policies? & Auditability \\
Which packages have records of AI-based cryptanalysis newer than a given date? & AI-based cryptanalysis \\
\bottomrule
\end{tabular}
\end{table}

When the security state of the package of a dependent artifact changes, a query over the dependency metadata lists the packages that depend on it, which is the propagation of Section~\ref{sec:lifecycle}.

\subsection{Cryptographic bill of materials representation}
\label{sec:cbom}
A package is represented in a cryptographic bill of materials (CBOM), so that the model can be exchanged with tools that already read this format~\cite{cyclonedx}. The CycloneDX specification describes cryptographic assets of the kinds algorithm, certificate, protocol and related cryptographic material, and the dependencies among components. Table~\ref{tab:cbom} shows how the elements of the model map to it. For certificates and key material the bill of materials holds descriptive information only, never the secret values (Section~\ref{sec:ops}).

\begin{table}[t]
\caption{Mapping of the model to a cryptographic bill of materials.}
\label{tab:cbom}
\small
\begin{tabular}{@{}p{3.1cm} p{4.5cm}@{}}
\toprule
Model & Bill of materials \\
\midrule
Algorithm (facet 4) & Cryptographic asset of kind algorithm \\
Protocol, ciphersuite (facets 5, 6) & Cryptographic asset of kind protocol \\
Certificates; key material (descriptive information) & Assets of kind certificate and related cryptographic material \\
Implementation, software, firmware, hardware (facet 8) & Components \\
Dependency, supply chain and deployment dependency graphs & Dependencies between components and assets \\
Goals, assumptions, hardness, lifecycle and security states, further aspects & Not carried; kept in other files of the package \\
\bottomrule
\end{tabular}
\end{table}

A bill of materials does not cover all dependencies clearly and at a fine granularity, so the dependent artifacts that it does not describe, such as entropy sources, trusted components and policies, are carried by the other files of the package and by their own packages (Section~\ref{sec:dependents}). The cryptographic supply chain, described by the bill of materials, is paired with a cryptographic dependency graph~\cite{kundu26quantum}. Since both describe the same artifacts, they must agree.

\paragraph{Consistency across graphs, packages and bills of materials.}
In addition to the checks of Section~\ref{sec:consistency}, we check that:
\begin{itemize}
  \item every algorithm and protocol in the composition graphs of a package appears as an asset in its bill of materials, and every asset in the bill of materials appears in a composition graph or is recorded as a dependency;
  \item every dependency in the bill of materials corresponds to an edge of the dependency, supply chain or deployment dependency graph, and every such edge appears in the bill of materials or is carried by the package of the dependent artifact;
  \item the values in the queryable metadata of a package agree with the files of the package, for example the algorithms used, the lifecycle phase and the security state;
  \item every dependency declared by a package refers to a package that exists, and the security state of the referenced package is reflected in the metadata that depends on it.
\end{itemize}
A violation indicates that the bill of materials, the graphs or the metadata are out of date or incomplete. The checks are repeated when the bill of materials is regenerated, for example after an update or migration.

\section{Implementation Best Practices}
\label{sec:impl}

The paper does not propose a new implementation. Instead, this section collects implementation best practices that are available in NIST standards and guidelines and in cryptographic engineering practice, and organizes them by the facets and lifecycle phases above. Table~\ref{tab:impl} summarizes them; the following paragraphs give the detail.

\begin{table*}[t]
\caption{Implementation best practices by facet and lifecycle phase.}
\label{tab:impl}
\small
\begin{tabular}{@{}p{2.8cm} p{8.0cm} p{2.4cm} p{3.0cm}@{}}
\toprule
Area & Practice & Source & Facets / phases \\
\midrule
Validated modules and algorithms & Use algorithms validated under the Cryptographic Algorithm Validation Program in modules validated against FIPS 140-3; use approved algorithms and plan transitions & \cite{fips1403,cmvp,sp800131a} & 4, 8, 9; implementation, provider configuration \\
Entropy and random bits & Use entropy sources assessed under SP 800-90B with its health tests, approved generators under SP 800-90A, constructions under SP 800-90C; ensure the source is available before first use of keys & \cite{sp80090a,sp80090b,sp80090c,heninger12} & 3; dependent artifact; onboarding, provisioning \\
Key generation and management & Generate keys per SP 800-133; separate keys by purpose; manage cryptoperiods, storage, backup and destruction per SP 800-57 & \cite{sp800133,sp80057} & Secrets lifecycle \\
Key establishment and derivation & Follow SP 800-56A for pair-wise key establishment, and SP 800-108 for key derivation & \cite{sp80056a,sp800108} & 4--6; implementation time \\
Correct use of modes & Follow the usage rules of the mode, for example the uniqueness of the initialization vector in GCM & \cite{sp80038d} & 4, 8; runtime \\
Protocol configuration & Configure TLS according to SP 800-52; disable weak and unsupported options; use secure defaults & \cite{sp80052} & 7, 9, 10, 11; configuration time \\
Side-channel resistance & Avoid secret-dependent branches and memory accesses in code handling secrets; meet the attack-mitigation requirements of FIPS 140-3 at the target level & \cite{kocher96,fips1403} & 8; implementation time, runtime \\
Self-tests & Run power-up and conditional self-tests, including known-answer tests and pairwise consistency tests for key pairs & \cite{fips1403} & 8, 12; start state \\
Secrets in memory and logs & Zeroize secrets explicitly when no longer needed; never write secrets to logs; log only non-secret events & \cite{cwe532,sp80092,fips1403} & Observability; runtime, offboarding \\
Supply chain and build & Follow secure software development practices, supply chain risk management, and firmware resiliency guidance & \cite{sp800218,sp800161,sp800193} & 8, 9; supply chain graph \\
Testing & Test against known-answer vectors and adversarial test suites; fuzz parsers and protocol state machines & \cite{wycheproof} & Implementation time \\
Update and migration & Plan algorithm transitions and migration to post-quantum algorithms; keep the ability to change algorithms and configurations & \cite{sp800131a,ir8547} & Update time; being migrated \\
\bottomrule
\end{tabular}
\end{table*}

\paragraph{Validated modules and algorithms.}
NIST validates algorithm implementations and cryptographic modules, the latter against FIPS 140-3, which defines security requirements at several levels~\cite{fips1403,cmvp}. Using validated implementations in their approved mode is a primary best practice; SP 800-131A lists the algorithms and key lengths that are acceptable and those being transitioned~\cite{sp800131a}. For the running example, a validated library whose approved mode includes the chosen algorithms is the starting point of the provider-side configuration (facet 9).

\paragraph{Entropy.}
Entropy is a dependent artifact (Section~\ref{sec:entropy}). SP 800-90B specifies how entropy sources are validated, including continuous health tests on their output; SP 800-90A specifies deterministic random bit generators; and SP 800-90C specifies how they are constructed from entropy sources~\cite{sp80090b,sp80090a,sp80090c}. Analysis of random number generators with input also shows that the design of how a generator collects and mixes entropy matters for its robustness~\cite{dodis13}. A system should not generate keys before its generator is seeded, which the weak-key findings illustrate~\cite{heninger12}; this is a precondition of the start state (facet 12).

\paragraph{Secrets.}
SP 800-133 covers the generation of keys and SP 800-57 their management through their life: cryptoperiods, storage, backup, and destruction~\cite{sp800133,sp80057}. Keys are used for one purpose. In memory, secrets are zeroized explicitly once they are no longer needed; the code must ensure that the compiler does not remove the zeroization. This matches the secrets lifecycle of Section~\ref{sec:lifecycle}.

\paragraph{Algorithms and modes.}
Key establishment follows SP 800-56A and key derivation SP 800-108~\cite{sp80056a,sp800108}. Modes of operation come with usage conditions that must be met; for GCM, SP 800-38D requires the uniqueness of initialization vectors under a given key~\cite{sp80038d}, which is an example of an operational requirement that calls for atomic update of a counter (Section~\ref{sec:ops}).

\paragraph{Configuration.}
Configuration is part of the implementation. NIST guidance for TLS selects the protocol versions and ciphersuites to enable~\cite{sp80052}. Provider-side configuration sets safe defaults; deployer-side and consumer-side configuration should not reduce them.

\paragraph{Side channels and observability.}
Code that handles secrets should have no secret-dependent control flow or memory access, since timing differences reveal secrets~\cite{kocher96}. FIPS 140-3 includes requirements on self-tests and on mitigating attacks at higher security levels~\cite{fips1403}. Logging and debugging facilities must respect the principle of Section~\ref{sec:ops}: secrets are never written to logs~\cite{cwe532}, while log management for other events follows established guidance~\cite{sp80092}.

\paragraph{Supply chain, build and testing.}
The implementation artifact has a supply chain over hardware, firmware and software. NIST guidance addresses secure software development~\cite{sp800218}, cybersecurity supply chain risk management~\cite{sp800161} and platform firmware resiliency~\cite{sp800193}. Testing against known-answer vectors, adversarial test suites and fuzzing finds implementation flaws~\cite{wycheproof}.

\paragraph{Update and migration.}
Algorithms are transitioned over time, most recently to post-quantum algorithms~\cite{ir8547,fips203,fips204,fips205}. Implementations should allow algorithms and configurations to be changed, which corresponds to the update and being-migrated states.

\section{Illustration: a Hybrid TLS Ciphersuite}
\label{sec:hybrid}

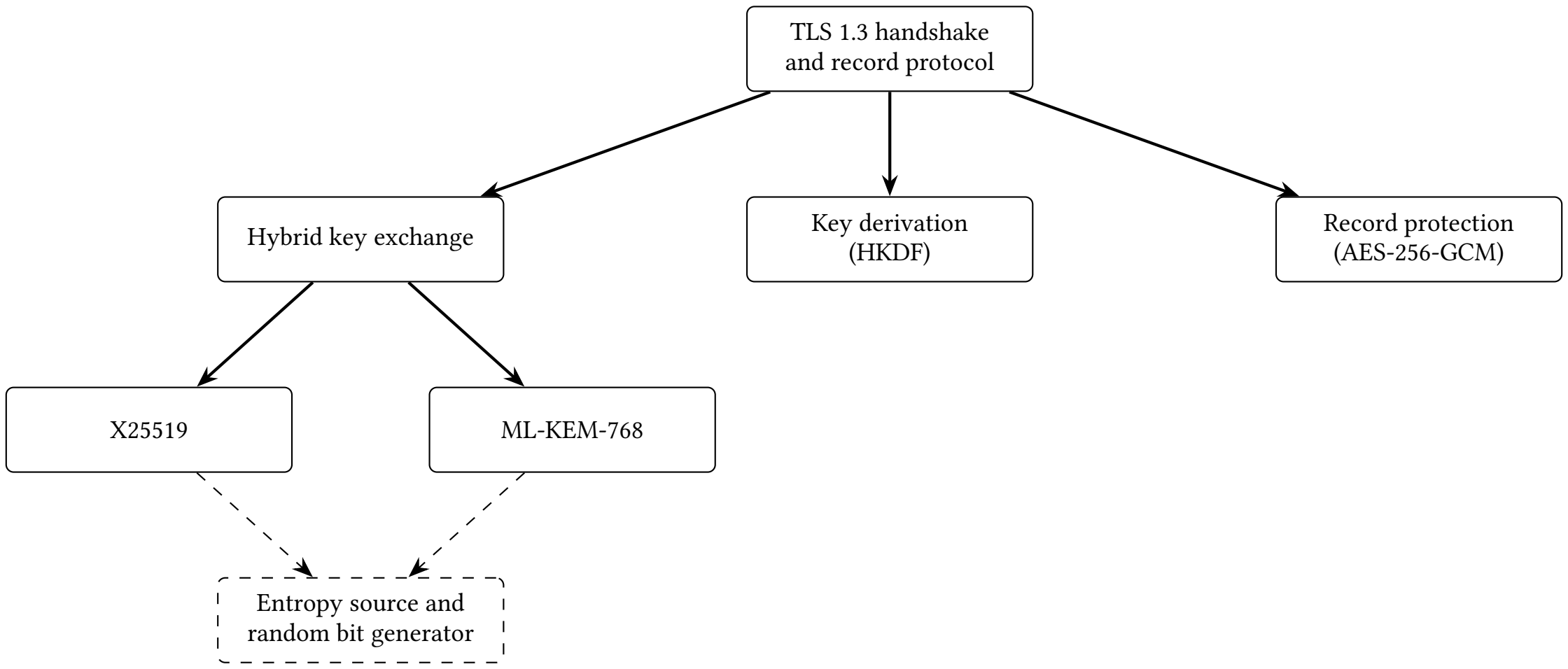
\begin{figure*}[t]
\centering
\begin{tikzpicture}[
  box/.style={draw, rounded corners=2pt, minimum width=2.7cm, minimum height=0.8cm, align=center, font=\footnotesize},
  dep/.style={box, dashed},
  arr/.style={-{Stealth[length=2mm]}, thick},
  darr/.style={-{Stealth[length=2mm]}, dashed}]
  \node[box] (tls) at (6.5,0) {TLS 1.3 handshake\\and record protocol};
  \node[box] (kx)  at (1.5,-1.8) {Hybrid key exchange};
  \node[box] (ks)  at (6.5,-1.8) {Key derivation\\(HKDF)};
  \node[box] (rec) at (11.5,-1.8) {Record protection\\(AES-256-GCM)};
  \node[box] (x)   at (-0.5,-3.6) {X25519};
  \node[box] (m)   at (3.5,-3.6) {ML-KEM-768};
  \node[dep] (ent) at (1.5,-5.4) {Entropy source and\\random bit generator};
  \draw[arr] (tls) -- (kx);
  \draw[arr] (tls) -- (ks);
  \draw[arr] (tls) -- (rec);
  \draw[arr] (kx) -- (x);
  \draw[arr] (kx) -- (m);
  \draw[darr] (x) -- (ent);
  \draw[darr] (m) -- (ent);
\end{tikzpicture}
\caption{Composition graph of an illustrative hybrid TLS~1.3 ciphersuite. Solid edges: composed of; dashed: depends on.}
\Description{A tree: the TLS 1.3 handshake and record protocol is composed of a hybrid key exchange, key derivation and record protection; the hybrid key exchange is composed of X25519 and ML-KEM-768, both of which depend on an entropy source and random bit generator.}
\label{fig:hybrid}
\end{figure*}

Figure~\ref{fig:hybrid} shows the composition graph of a hybrid ciphersuite for TLS~1.3~\cite{rfc8446}, in which key exchange combines X25519~\cite{rfc7748} with ML-KEM-768~\cite{fips203}, key derivation uses HKDF~\cite{rfc5869}, and records are protected with AES-256-GCM~\cite{sp80038d}. The configuration is illustrative. The graph makes visible that the entropy source and generator feed key generation, and that two hardness problems underlie the hybrid key exchange (Figure~\ref{fig:hardness}).

We trace the example through the model.
\begin{itemize}
  \item \emph{Facets and graphs.} Table~\ref{tab:facets} gives its twelve facets; its goals, assumptions and hardness are graphs 1--3 (Figure~\ref{fig:hardness}); its composition is graphs 4, 5 and 7 (Figure~\ref{fig:hybrid}); the handshake between client and server is graph 6; and the library, platform, entropy source and policies are graph 8.
  \item \emph{Lifecycle.} The ciphersuite is designed and composed from a classical and a post-quantum key exchange, implemented in a library, configured by the provider (approved-mode build), the deployer (server groups and ciphersuites) and the consumer (client settings), deployed, and run. Provisioning seeds the generator before the first handshake.
  \item \emph{Migration.} Moving from a classical to the hybrid key exchange is an instance of the being-migrated state. The deployment dependency graph lists the servers, libraries and configurations that use the classical group, and the update state is the point at which the configuration is changed.
  \item \emph{Security state.} If a weakness in an entropy source is found, the entropy is weakened, the generated keys are weakened, and the handshakes that use them are weakened (propagation, Section~\ref{sec:lifecycle}).
  \item \emph{Observability.} A debugging level may log the negotiated group and ciphersuite and the handshake state, but never the key shares, shared secrets or session keys.
\end{itemize}

\section{Related Work}
\label{sec:related}

\paragraph{Goals and hardness.}
Provable security formalizes the goals of a protocol, in the setting of entity authentication and key distribution, and relates them to hardness assumptions~\cite{bellare93}. Composition frameworks treat protocols that are run together and with other protocols~\cite{canetti01}. Our goals and hardness graphs make such relationships explicit as graph structure, and extend them to the configured hard problems and the elements below the protocol level.

\paragraph{Entropy, keys and modules.}
NIST specifies random bit generators and the entropy sources used for them~\cite{sp80090a,sp80090b,sp80090c}, key generation and management~\cite{sp800133,sp80057}, and requirements for cryptographic modules~\cite{fips1403}. The robustness of generators with input has been studied formally~\cite{dodis13}. These treat entropy, keys and modules individually.

\paragraph{Verifiable randomness.}
Verifiable random functions~\cite{micali99,rfc9381}, randomness beacons~\cite{rabin83} and verifiable delay functions~\cite{boneh18} allow randomness to be checked by others. In our model each is a dependent artifact, with its own facets.

\paragraph{Threat graphs.}
Attack trees represent threats as a tree of goals and subgoals~\cite{schneier99}. Our threat and trust assumptions graphs are for a primitive, and sit together with the other graphs of an artifact.

\paragraph{Attack graphs.}
Attack graphs describe how vulnerabilities can be chained into multi-step attack paths. GRAPHENE builds such graphs with the help of AI: it extracts the preconditions and postconditions of vulnerabilities from security text, links them into attack chains organized by hardware, system, network, cryptography and machine-learning layers, and scores the paths~\cite{graphene24,graphene23}. A second line of work uses large language models, with retrieval, to generate attack graphs by chaining vulnerabilities according to their preconditions and effects, and to build attack graphs from threat reports~\cite{crystalball24,prapty24}. Its cryptography layer treats attack paths through cryptographic components in a deployed infrastructure. These cryptography attack graphs and the graphs of this paper are complementary: the former describe attack paths over deployed components, and the latter describe the structure of the cryptographic artifacts themselves.

\paragraph{Inventories.}
The CycloneDX bill-of-materials specification includes a cryptographic bill of materials~\cite{cyclonedx}, which inventories cryptographic assets, and software bills of materials list the components of software~\cite{ntiasbom}. These record what is present and how components depend on each other. Work on cryptographic observability pairs a cryptographic supply chain, described as a cryptographic bill of materials, with a cryptographic dependency graph, and relates supply chain dependencies and cryptographic dependencies to each other in both directions~\cite{kundu26quantum}. However, a cryptographic bill of materials does not cover all dependencies clearly and at a fine granularity. This paper treats each dependent artifact as an artifact in its own right, with its own facets, graphs and lifecycle (Section~\ref{sec:artifacts}).

\paragraph{Security states.}
The security state of a network device has been defined from measures of its sensitivity, its vulnerability and its degree of compromise, derived from network flow data, and its security lifecycle has been modeled as a state diagram in which events such as data exfiltration and remediation move the device between compromised and protected states~\cite{kundu2017securityanalyticsnetworkflow}. We apply the notion of security states and their transitions to cryptography artifacts and to their dependencies, secrets and entropy (Section~\ref{sec:lifecycle}).

\paragraph{Implementation and incidents.}
Implementation attacks exploit properties of how an algorithm is realized~\cite{kocher96}. Entropy failures in deployed systems~\cite{dsa1571,heninger12,lenstra12} and random generator weaknesses~\cite{bernstein16,checkoway14} show dependencies failing in practice.

\paragraph{Migration and AI-based cryptanalysis.}
NIST has standardized post-quantum algorithms~\cite{fips203,fips204,fips205} and published its plan for the transition~\cite{ir8547}. Deep learning has been used to improve attacks on a reduced-round block cipher~\cite{gohr19}.

\paragraph{Export controls.}
Cryptography is subject to export control through the Wassenaar Arrangement's dual-use list~\cite{wassenaar}.

\section{Discussion}
\label{sec:discussion}

The twelve facets and the eight graphs are intended to be applied together; the consistency checks of Section~\ref{sec:consistency} are one way to apply them. We return to the four motivations of the introduction.

\paragraph{Better cryptographic engineering.}
Table~\ref{tab:impl} associates each practice with the facets and phases where it applies, so an engineer can see where each practice is needed, and the facets make explicit the configurations of provider, deployer and consumer, which are often left implicit.

\paragraph{Migration to post-quantum cryptography.}
Migration requires finding every use of an algorithm that is to be replaced. The composition, dependency and deployment dependency graphs list the ciphersuites, implementations and configurations that use it; the being-migrated and update states, with their preconditions and postconditions, state what must hold before and after. With the package metadata of Section~\ref{sec:package}, finding every use of the algorithm is a query, as is finding which artifacts are not quantum-safe.

\paragraph{Cryptographic agility.}
Changing an algorithm or ciphersuite requires knowing what is composed of what, and what depends on what. The composition graphs and the configuration facets show which changes are local and which propagate, and the agility and composability aspects record which artifacts can be changed this way.

\paragraph{AI-based cryptanalysis.}
The hardness assumptions graph makes the problems on which an artifact rests explicit, including configured hard problems and hard problems yet to be determined, so that a change in confidence in one problem can be traced to the goals that rest on it. The aspect of AI-adversarial cryptanalysis records the state of known AI-based attacks against each artifact. AI models are also among the dependent artifacts, with their own lifecycle.

\paragraph{Relation to cryptographic bills of materials.}
A cryptographic bill of materials inventories cryptographic assets such as algorithms, certificates, protocols and key material, and their dependencies~\cite{cyclonedx}. A bill of materials of this kind does not cover all dependencies clearly and at a fine granularity, which is the gap that treating dependent artifacts as artifacts in their own right is meant to close. The model of this paper can be exported to such a form: artifacts and dependent artifacts become components, and the dependency, supply chain and deployment dependency graphs become the dependencies between them. The model carries more than an inventory: goals, hardness and threat and trust assumptions, lifecycle and security states, and the preconditions and postconditions of each operational state.

\section{Limitations}

This is a conceptual work. It does not include an implementation of the model or an evaluation; Section~\ref{sec:impl} collects practices from existing standards and does not validate them against the model. The transitions of Figure~\ref{fig:opstates} and the node and edge definitions of Table~\ref{tab:graphs} are proposals that need to be refined with use. The informal readings of security states and lifecycle phases are intended to help understanding, and are not formal definitions. The package layout and metadata fields are illustrative and not a specification. The running example is illustrative and does not describe a specific product.

\section{Conclusions}

We have presented a model for cryptography artifacts and for the artifacts they depend on, a twelve-facet description, eight graph representations with consistency checks, a treatment of entropy sources, verifiable entropy and verifiable randomness, a lifecycle with operational and security states and their propagation, requirements for operation, auditability and observability, including that secrets are never observable at any privilege level, nine further aspects of origin, assurance and fitness, a packaging of each artifact with queryable metadata, a collection of implementation best practices organized by facet and phase, and a relation to cryptographic bills of materials. A structure of artifacts, with clear requirements and explanations, supports better cryptographic engineering, migration to post-quantum cryptography, cryptographic agility and the response to AI-based cryptanalysis.

\bibliographystyle{ACM-Reference-Format}
\bibliography{main}

@inproceedings{bellare93,
  author = {Bellare, Mihir and Rogaway, Phillip},
  title = {Entity Authentication and Key Distribution},
  booktitle = {Advances in Cryptology -- CRYPTO '93},
  series = {LNCS},
  volume = {773},
  publisher = {Springer},
  year = {1994}
}

@inproceedings{canetti01,
  author = {Canetti, Ran},
  title = {Universally Composable Security: A New Paradigm for Cryptographic Protocols},
  booktitle = {Proc. 42nd IEEE Symposium on Foundations of Computer Science (FOCS)},
  year = {2001}
}

@article{schneier99,
  author = {Schneier, Bruce},
  title = {Attack Trees},
  journal = {Dr. Dobb's Journal},
  volume = {24},
  number = {12},
  year = {1999}
}

@inproceedings{kocher96,
  author = {Kocher, Paul C.},
  title = {Timing Attacks on Implementations of {Diffie-Hellman}, {RSA}, {DSS}, and Other Systems},
  booktitle = {Advances in Cryptology -- CRYPTO '96},
  series = {LNCS},
  volume = {1109},
  publisher = {Springer},
  year = {1996}
}

@inproceedings{heninger12,
  author = {Heninger, Nadia and Durumeric, Zakir and Wustrow, Eric and Halderman, J. Alex},
  title = {Mining Your {Ps} and {Qs}: Detection of Widespread Weak Keys in Network Devices},
  booktitle = {Proc. 21st USENIX Security Symposium},
  year = {2012}
}

@inproceedings{checkoway14,
  author = {Checkoway, Stephen and Niederhagen, Ruben and Everspaugh, Adam and Green, Matthew and Lange, Tanja and Ristenpart, Thomas and Bernstein, Daniel J. and Maskiewicz, Jake and Shacham, Hovav and Fredrikson, Matthew},
  title = {On the Practical Exploitability of {Dual EC} in {TLS} Implementations},
  booktitle = {Proc. 23rd USENIX Security Symposium},
  year = {2014}
}

@incollection{bernstein16,
  author = {Bernstein, Daniel J. and Lange, Tanja and Niederhagen, Ruben},
  title = {Dual {EC}: A Standardized Back Door},
  booktitle = {The New Codebreakers},
  series = {LNCS},
  volume = {9100},
  publisher = {Springer},
  year = {2016}
}

@misc{dsa1571,
  author = {{Debian Security Team}},
  title = {{DSA-1571-1} openssl -- predictable random number generator},
  howpublished = {Debian Security Advisory},
  year = {2008}
}

@techreport{sp80057,
  author = {Barker, Elaine},
  title = {Recommendation for Key Management: Part 1 -- General},
  institution = {National Institute of Standards and Technology},
  type = {NIST Special Publication},
  number = {800-57 Part 1 Rev. 5},
  year = {2020}
}

@techreport{sp80090a,
  author = {Barker, Elaine and Kelsey, John},
  title = {Recommendation for Random Number Generation Using Deterministic Random Bit Generators},
  institution = {National Institute of Standards and Technology},
  type = {NIST Special Publication},
  number = {800-90A Rev. 1},
  year = {2015}
}

@techreport{sp80090b,
  author = {Turan, Meltem S{\"o}nmez and Barker, Elaine and Kelsey, John and McKay, Kerry and Baish, Mary and Boyle, Mike},
  title = {Recommendation for the Entropy Sources Used for Random Bit Generation},
  institution = {National Institute of Standards and Technology},
  type = {NIST Special Publication},
  number = {800-90B},
  year = {2018}
}

@techreport{sp80038d,
  author = {Dworkin, Morris},
  title = {Recommendation for Block Cipher Modes of Operation: {Galois/Counter Mode (GCM)} and {GMAC}},
  institution = {National Institute of Standards and Technology},
  type = {NIST Special Publication},
  number = {800-38D},
  year = {2007}
}

@techreport{fips1403,
  author = {{National Institute of Standards and Technology}},
  title = {Security Requirements for Cryptographic Modules},
  institution = {NIST},
  type = {Federal Information Processing Standard},
  number = {FIPS 140-3},
  year = {2019}
}

@techreport{fips203,
  author = {{National Institute of Standards and Technology}},
  title = {Module-Lattice-Based Key-Encapsulation Mechanism Standard},
  institution = {NIST},
  type = {Federal Information Processing Standard},
  number = {FIPS 203},
  year = {2024}
}

@techreport{rfc8446,
  author = {Rescorla, Eric},
  title = {The Transport Layer Security ({TLS}) Protocol Version 1.3},
  institution = {IETF},
  type = {RFC},
  number = {8446},
  year = {2018}
}

@techreport{rfc7748,
  author = {Langley, Adam and Hamburg, Mike and Turner, Sean},
  title = {Elliptic Curves for Security},
  institution = {IETF},
  type = {RFC},
  number = {7748},
  year = {2016}
}

@techreport{rfc5869,
  author = {Krawczyk, Hugo and Eronen, Pasi},
  title = {{HMAC}-based Extract-and-Expand Key Derivation Function ({HKDF})},
  institution = {IETF},
  type = {RFC},
  number = {5869},
  year = {2010}
}

@misc{cyclonedx,
  author = {{CycloneDX}},
  title = {{CycloneDX} Bill of Materials Specification, Cryptographic Bill of Materials ({CBOM})},
  howpublished = {\url{https://cyclonedx.org}},
  year = {2024}
}

@misc{wassenaar,
  author = {{Wassenaar Arrangement}},
  title = {List of Dual-Use Goods and Technologies and Munitions List, Category 5 Part 2: Information Security},
  howpublished = {\url{https://www.wassenaar.org}}
}

@misc{cmvp,
  author = {{National Institute of Standards and Technology}},
  title = {Cryptographic Module Validation Program and Cryptographic Algorithm Validation Program},
  howpublished = {\url{https://csrc.nist.gov/projects/cryptographic-module-validation-program}}
}

@techreport{sp800131a,
  author = {Barker, Elaine and Roginsky, Allen},
  title = {Transitioning the Use of Cryptographic Algorithms and Key Lengths},
  institution = {National Institute of Standards and Technology},
  type = {NIST Special Publication},
  number = {800-131A Rev. 2},
  year = {2019}
}

@techreport{sp80090c,
  author = {Barker, Elaine and Kelsey, John and McKay, Kerry and Roginsky, Allen and Turan, Meltem S{\"o}nmez},
  title = {Recommendation for Random Bit Generator ({RBG}) Constructions},
  institution = {National Institute of Standards and Technology},
  type = {NIST Special Publication (draft)},
  number = {800-90C},
  year = {2024}
}

@techreport{sp800133,
  author = {Barker, Elaine and Roginsky, Allen and Davis, Richard},
  title = {Recommendation for Cryptographic Key Generation},
  institution = {National Institute of Standards and Technology},
  type = {NIST Special Publication},
  number = {800-133 Rev. 2},
  year = {2020}
}

@techreport{sp80056a,
  author = {Barker, Elaine and Chen, Lily and Roginsky, Allen and Vassilev, Apostol and Davis, Richard},
  title = {Recommendation for Pair-Wise Key-Establishment Schemes Using Discrete Logarithm Cryptography},
  institution = {National Institute of Standards and Technology},
  type = {NIST Special Publication},
  number = {800-56A Rev. 3},
  year = {2018}
}

@techreport{sp800108,
  author = {Chen, Lily and Moody, Dustin and Regenscheid, Andrew and Robinson, Angela and Randall, Karen},
  title = {Recommendation for Key Derivation Using Pseudorandom Functions},
  institution = {National Institute of Standards and Technology},
  type = {NIST Special Publication},
  number = {800-108 Rev. 1},
  year = {2022}
}

@techreport{sp80052,
  author = {McKay, Kerry and Cooper, David},
  title = {Guidelines for the Selection, Configuration, and Use of Transport Layer Security ({TLS}) Implementations},
  institution = {National Institute of Standards and Technology},
  type = {NIST Special Publication},
  number = {800-52 Rev. 2},
  year = {2019}
}

@techreport{sp80092,
  author = {Kent, Karen and Souppaya, Murugiah},
  title = {Guide to Computer Security Log Management},
  institution = {National Institute of Standards and Technology},
  type = {NIST Special Publication},
  number = {800-92},
  year = {2006}
}

@techreport{sp800218,
  author = {Souppaya, Murugiah and Scarfone, Karen and Dodson, Donna},
  title = {Secure Software Development Framework ({SSDF}) Version 1.1},
  institution = {National Institute of Standards and Technology},
  type = {NIST Special Publication},
  number = {800-218},
  year = {2022}
}

@techreport{sp800161,
  author = {Boyens, Jon and Smith, Angela and Bartol, Nadya and Winkler, Kris and Holbrook, Alex and Fallon, Matthew},
  title = {Cybersecurity Supply Chain Risk Management Practices for Systems and Organizations},
  institution = {National Institute of Standards and Technology},
  type = {NIST Special Publication},
  number = {800-161 Rev. 1},
  year = {2022}
}

@techreport{sp800193,
  author = {Regenscheid, Andrew},
  title = {Platform Firmware Resiliency Guidelines},
  institution = {National Institute of Standards and Technology},
  type = {NIST Special Publication},
  number = {800-193},
  year = {2018}
}

@techreport{ir8547,
  author = {Moody, Dustin and Perlner, Ray and Regenscheid, Andrew and Robinson, Angela and Cooper, David},
  title = {Transition to Post-Quantum Cryptography Standards},
  institution = {National Institute of Standards and Technology},
  type = {NIST Internal Report (initial public draft)},
  number = {8547},
  year = {2024}
}

@misc{cwe532,
  author = {{MITRE}},
  title = {{CWE-532}: Insertion of Sensitive Information into Log File},
  howpublished = {Common Weakness Enumeration}
}

@misc{wycheproof,
  author = {{Google}},
  title = {Project Wycheproof},
  howpublished = {\url{https://github.com/google/wycheproof}}
}

@techreport{fips204,
  author = {{National Institute of Standards and Technology}},
  title = {Module-Lattice-Based Digital Signature Standard},
  institution = {NIST},
  type = {Federal Information Processing Standard},
  number = {FIPS 204},
  year = {2024}
}

@techreport{fips205,
  author = {{National Institute of Standards and Technology}},
  title = {Stateless Hash-Based Digital Signature Standard},
  institution = {NIST},
  type = {Federal Information Processing Standard},
  number = {FIPS 205},
  year = {2024}
}

@inproceedings{gohr19,
  author = {Gohr, Aron},
  title = {Improving Attacks on Round-Reduced {Speck32/64} Using Deep Learning},
  booktitle = {Advances in Cryptology -- CRYPTO 2019},
  series = {LNCS},
  volume = {11693},
  publisher = {Springer},
  year = {2019}
}

@inproceedings{micali99,
  author = {Micali, Silvio and Rabin, Michael and Vadhan, Salil},
  title = {Verifiable Random Functions},
  booktitle = {Proc. 40th IEEE Symposium on Foundations of Computer Science (FOCS)},
  year = {1999}
}

@techreport{rfc9381,
  author = {Goldberg, Sharon and Reyzin, Leonid and Papadopoulos, Dimitrios and Vcelak, Jan},
  title = {Verifiable Random Functions ({VRFs})},
  institution = {IETF},
  type = {RFC},
  number = {9381},
  year = {2023}
}

@article{rabin83,
  author = {Rabin, Michael O.},
  title = {Transaction Protection by Beacons},
  journal = {Journal of Computer and System Sciences},
  volume = {27},
  number = {2},
  year = {1983}
}

@inproceedings{boneh18,
  author = {Boneh, Dan and Bonneau, Joseph and B{\"u}nz, Benedikt and Fisch, Ben},
  title = {Verifiable Delay Functions},
  booktitle = {Advances in Cryptology -- CRYPTO 2018},
  series = {LNCS},
  volume = {10991},
  publisher = {Springer},
  year = {2018}
}

@inproceedings{lenstra12,
  author = {Lenstra, Arjen K. and Hughes, James P. and Augier, Maxime and Bos, Joppe W. and Kleinjung, Thorsten and Wachter, Christophe},
  title = {Public Keys},
  booktitle = {Advances in Cryptology -- CRYPTO 2012},
  series = {LNCS},
  volume = {7417},
  publisher = {Springer},
  year = {2012}
}

@inproceedings{dodis13,
  author = {Dodis, Yevgeniy and Pointcheval, David and Ruhault, Sylvain and Vergnaud, Damien and Wichs, Daniel},
  title = {Security Analysis of Pseudorandom Number Generators with Input: {/dev/random} is not Robust},
  booktitle = {Proc. ACM Conference on Computer and Communications Security (CCS)},
  year = {2013}
}

@misc{hybriddesign,
  author = {Stebila, Douglas and Fluhrer, Scott and Gueron, Shay},
  title = {Hybrid key exchange in {TLS} 1.3},
  howpublished = {IETF Internet-Draft, draft-ietf-tls-hybrid-design},
  year = {2024}
}

@techreport{ntiasbom,
  author = {{National Telecommunications and Information Administration}},
  title = {The Minimum Elements For a Software Bill of Materials ({SBOM})},
  institution = {U.S. Department of Commerce},
  year = {2021}
}

@misc{graphene23,
  author = {Jin, Xin and Sun, Jiahao and Katsis, Charalampos and Bertino, Elisa and Kundu, Ashish and Sang, Fan and Kompella, Ramana Rao},
  title = {{GRAPHENE}: Infrastructure Security Posture Analysis with {AI}-generated Attack Graphs},
  howpublished = {arXiv:2312.13119},
  year = {2023}
}

@inproceedings{graphene24,
  author = {Katsis, Charalampos and Jin, Xin and Sang, Fan and Sun, Jiahao and Bertino, Elisa and Kompella, Ramana Rao and Kundu, Ashish},
  title = {{GRAPHENE}: Towards Data-driven Holistic Security Posture Analysis using {AI}-generated Attack Graphs},
  booktitle = {Proc. IEEE 10th International Conference on Collaboration and Internet Computing (CIC)},
  year = {2024},
  doi = {10.1109/CIC62241.2024.00012}
}

@article{shor97,
  author = {Shor, Peter W.},
  title = {Polynomial-Time Algorithms for Prime Factorization and Discrete Logarithms on a Quantum Computer},
  journal = {SIAM Journal on Computing},
  volume = {26},
  number = {5},
  pages = {1484--1509},
  year = {1997}
}

@inproceedings{crystalball24,
  author = {Prapty, Renascence Tarafder and Kundu, Ashish and Iyengar, Arun},
  title = {Poster: {CrystalBall} -- Attack Graphs Using Large Language Models and {RAGs}},
  booktitle = {Proc. 44th IEEE International Conference on Distributed Computing Systems (ICDCS)},
  pages = {1450--1451},
  year = {2024},
  doi = {10.1109/ICDCS60910.2024.00146}
}

@misc{prapty24,
  author = {Prapty, Renascence Tarafder and Kundu, Ashish and Iyengar, Arun},
  title = {Using Retriever Augmented Large Language Models for Attack Graph Generation},
  howpublished = {arXiv:2408.05855},
  year = {2024}
}

@misc{kundu2017securityanalyticsnetworkflow,
  title = {Security Analytics of Network Flow Data of {IoT} and Mobile Devices (Work-in-progress)},
  author = {Kundu, Ashish and Kundu, Chinmay and Budhraja, Karan K.},
  year = {2017},
  howpublished = {arXiv:1704.03049},
  eprint = {1704.03049},
  archivePrefix = {arXiv},
  primaryClass = {cs.CR},
  url = {https://arxiv.org/abs/1704.03049}
}

@misc{kundu26quantum,
  author = {Kundu, Ashish},
  title = {Quantum Secure Networks},
  howpublished = {Cisco Live 2026, session BRKETI-2008. \url{https://www.ciscolive.com/c/dam/r/ciscolive/global-event/docs/2026/pdf/BRKETI-2008.pdf}},
  year = {2026}
}

\end{document}